\documentclass[letterpaper]{article} 
\usepackage{aaai2027}  
\usepackage[hyphens]{url}  
\usepackage{graphicx} 
\usepackage{natbib}  
\usepackage{caption} 
\usepackage{algorithm}
\usepackage{algorithmic}

\usepackage{amsmath}
\usepackage{amssymb}

\usepackage{enumitem}

\usepackage{newfloat}
\usepackage{listings}
\DeclareCaptionStyle{ruled}{labelfont=normalfont,labelsep=colon,strut=off} 
\floatstyle{ruled}
\newfloat{listing}{tb}{lst}{}
\floatname{listing}{Listing}

\usepackage{booktabs}
\usepackage{multirow}

\title{SPA: A Structured Preference Attribution Framework for LLM-Based Explainable Recommendation}

\author{
    Yuxiang Li\textsuperscript{\rm 1},
    Yixin Song\textsuperscript{\rm 1},
    Dazhong Shen\textsuperscript{\rm 2},
    Chao Wang\textsuperscript{\rm 1,\rm 3}\corresponding
}
\affiliations{
    \textsuperscript{\rm 1}School of Artificial Intelligence and Data Science, University of Science and Technology of China\\
    \textsuperscript{\rm 2}Nanjing University of Aeronautics and Astronautic\\
    \textsuperscript{\rm 3}State Key Laboratory of Cognitive Intelligence\\
    liyuxiang2004@mail.ustc.edu.cn, yixinsong@mail.ustc.edu.cn, shendazhong@nua.edu.cn, wangchaoai@ustc.edu.cn

}

\begin{document}

\maketitle

\begin{abstract}
Large language models (LLMs) provide a promising foundation for jointly performing recommendation and generating personalized explanations. However, fluent explanations do not necessarily reflect the preference evidence most relevant to a specific user--item interaction. Existing methods often aggregate multiple preference cues or select them based primarily on semantic relevance, without explicitly assessing how individual cues support the corresponding recommendation. To address this limitation, we propose SPA, a Structured Preference Attribution framework for LLM-based explainable recommendation. SPA first generates structured preference factors that preserve fine-grained aspect, opinion, polarity, and contextual information. It then employs a lightweight factor-conditioned scorer and Shapley attribution to quantify the interaction-specific support of each factor for the current prediction. Finally, SPA incorporates selected factors, signed attribution signals, and scorer-derived interaction representations into an LLM through continuous and textual conditioning, enabling joint recommendation and decision-aligned explanation generation. Experiments on two review-based datasets demonstrate that SPA improves both recommendation performance and explanation quality. Further ablation studies and attribution analyses validate the effectiveness of its main components and show that the generated explanations better capture interaction-relevant fine-grained preferences. 

\end{abstract}

\begin{links}
    \link{Code}{https://github.com/Turtle707/SPA}
\end{links}

\section{Introduction}
Recommender systems increasingly mediate how users discover products and content. Beyond accurate ranking \cite{setrank, rethinking}, an explainable recommender should reveal the user preferences and item properties that support each recommendation, enabling users to better assess and trust the decision. Large language models (LLMs), with their strong semantic modeling and natural-language generation capabilities \cite{cedar}, provide a promising basis for jointly predicting user preferences and producing personalized explanations. However, linguistic fluency does not guarantee decision alignment: an explanation may sound plausible while emphasizing generic or secondary preferences rather than the factors most relevant to the current user--item recommendation.

Existing work has advanced explainable recommendation from explicit feature- and opinion-based models, such as EFM and MTER, to neural models that jointly predict preferences and generate explanations, such as NRT and PETER \cite{efm,mter,nrt,peter}. Pretrained language models and recent LLM-based approaches further improve fluency and personalization by incorporating personalized prompts, retrieved reviews, collaborative signals, or aspect information \cite{pepler,erra,xrec,maple}. Recent advances also explore the semantic alignment between 
collaborative filtering embeddings and LLM tokens \cite{face}. Nevertheless, existing explanation generation methods typically aggregate multiple preference cues or select them according to semantic relevance or latent attention, without explicitly quantifying how each cue supports a particular recommendation. Consequently, even personalized explanations may remain weakly aligned with the interaction-specific evidence behind the corresponding decision.

Bridging this gap raises three coupled challenges. First, preferences expressed in reviews are compositional: a single review often intertwines multiple aspects, opinions, and sentiment orientations. Holistic review representations can blur these distinctions, whereas isolated aspect terms discard the user's specific attitude toward each item property. Second, factor importance is interaction-specific; a preference that is decisive for one user--item pair may be redundant or irrelevant for another, requiring a principled mechanism to assess its contribution in context. Third, the identified factors and their interaction-specific importance must be incorporated into both prediction and generation, rather than being used only for post-hoc analysis, so that the recommendation and its explanation are grounded in shared preference evidence.

To address these challenges, we propose SPA, a Structured Preference Attribution framework for Recommendation and Explanation. SPA consists of three stages. First, Structured Factor Generation derives fine-grained preference factors from observable user and item context, representing each preference through its aspect group, aspect, opinion, polarity, and complete factor phrase. Second, Interaction-Specific Factor Attribution employs a lightweight factor-conditioned scorer to evaluate factor coalitions and applies Shapley attribution to estimate how strongly each factor supports the current prediction. Third, Attribution-Guided Joint Generation incorporates the selected factors, signed attribution signals, and the scorer's interaction representation into an LLM through continuous and textual conditioning, enabling the model to jointly produce a recommendation decision and a decision-aligned personalized explanation. Experiments on two review-based datasets demonstrate that SPA improves recommendation performance while generating explanations that better capture interaction-relevant fine-grained preferences. Our main contributions are summarized as follows:
\begin{itemize}
[leftmargin=1.2em,labelsep=0.35em,topsep=0.5pt,partopsep=0pt,itemsep=0pt,parsep=0pt]
\item We propose SPA, a unified framework that generates structured preference factors and incorporates their semantics, attribution signals, and interaction representations into an LLM for joint recommendation and explanation generation.

\item We introduce an interaction-specific attribution mechanism that treats structured preference factors as Shapley players and uses a lightweight factor-conditioned scorer to quantify their support for each user--item prediction.

\item Experiments on two review-based datasets demonstrate improvements in both recommendation and explanation quality, while ablation studies and attribution analyses validate the effectiveness of the proposed components.

\end{itemize}

\section{Related Work}

\subsection{Explainable Recommendation}

Explainable recommender systems aim to provide understandable rationales 
for recommendation results \cite{personalized}. Early methods such as EFM and MTER expose 
review-derived features, aspects, and opinions, while NRT, PETER, and 
PEPLER generate personalized natural-language explanations 
\cite{efm,mter,nrt,peter,pepler}. However, these methods generally do not explicitly distinguish the roles of multiple preference cues in a specific user--item interaction. As a result, the generated explanations may remain fluent yet weakly aligned with the evidence most relevant to the corresponding recommendation. Aspect-aware approaches further incorporate explicit preference information. ExpansionNet and NETE use aspect signals, whereas ERRA and MAPLE combine aspects with retrieved reviews or predicted preference cues \cite{expansionnet,nete,erra,maple}. These cues are mainly used for representation or generation guidance. In contrast, SPA treats structured preference factors as shared semantic units, quantifies their interaction-specific support, and uses the resulting signals for joint recommendation and explanation generation.

\subsection{Shapley-Based Attribution Analysis}

Shapley-based attribution explains model outputs by treating interpretable units as players and distributing coalition utility according to their marginal contributions. SHAP provides a general framework for additive feature attribution \cite{shap}, while later work emphasizes the importance of defining appropriate players and coalition values \cite{manyshap}. ConceptSHAP attributes predictions to high-level concepts, and HEDGE models interactions among words and phrases \cite{conceptshap,hedge}, demonstrating the value of semantically meaningful attribution units. PREF-SHAP further adapts Shapley attribution to pairwise preference models through task-specific value functions \cite{prefshap}. These studies suggest that effective attribution requires both semantically coherent players and a utility function aligned with the target task. Along this line, SPA treats structured preference factors as semantic players and defines coalition utility by their support for the full-factor prediction. Unlike post-hoc attribution methods, SPA incorporates the resulting interaction-specific signals into joint recommendation and explanation generation.

\vspace{-1ex}
\section{Task Formulation} 
Let $\mathcal{U}$ and $\mathcal{I}$ denote the sets of users and items, respectively. For a target user-item pair $(u,i)$, where $u \in \mathcal{U}$ and $i \in \mathcal{I}$, let $\mathcal{H}_{u}$ and $\mathcal{H}_{i}$ denote the observable interaction histories of user $u$ and item $i$, respectively:
\begin{equation} \mathcal{H}_{u} = \left\{ (j,x_{uj}) \mid j \in \mathcal{I}_{u} \right\}, \qquad \mathcal{H}_{i} = \left\{ (v,x_{vi}) \mid v \in \mathcal{U}_{i} \right\}, \label{eq:interaction_histories} \end{equation} 
where each historical interaction consists of the interacted counterpart and its associated review $x$. Here, $\mathcal{I}_{u}$ denotes the set of items previously interacted with by user $u$, and $\mathcal{U}_{i}$ denotes the set of users who previously interacted with item $i$. Additionally, let $\mathbf{m}_{i}$ denote the available metadata of item $i$, and $x_{ui}$ denote the review that is used to derive supervision during training but is unavailable at inference time. Therefore, the observable context for the target interaction is defined as \begin{equation} \mathcal{C}_{ui} = \left( u, i, \mathcal{H}_{u}, \mathcal{H}_{i}, \mathbf{m}_{i} \right). \label{eq:observable_context} \end{equation} Given $\mathcal{C}_{ui}$, the task is to jointly predict the preference probability $\hat{p}_{ui} \in [0,1]$ of user $u$ toward item $i$ and generate a corresponding natural-language explanation $\hat{e}_{ui}$: \begin{equation} \left(\hat{p}_{ui}, \hat{e}_{ui}\right) = \mathcal{M}\left(\mathcal{C}_{ui}\right), \label{eq:joint_task} \end{equation} where $\mathcal{M}$ denotes our proposed model SPA.

\vspace{-1ex}
\section{Methods}
In this section, we detail SPA, which captures interaction-specific preference information and leverages it to support both recommendation prediction and  explanation generation.

\begin{figure*}[t]
    \centering
    \includegraphics[
        width=0.96\textwidth
    ]{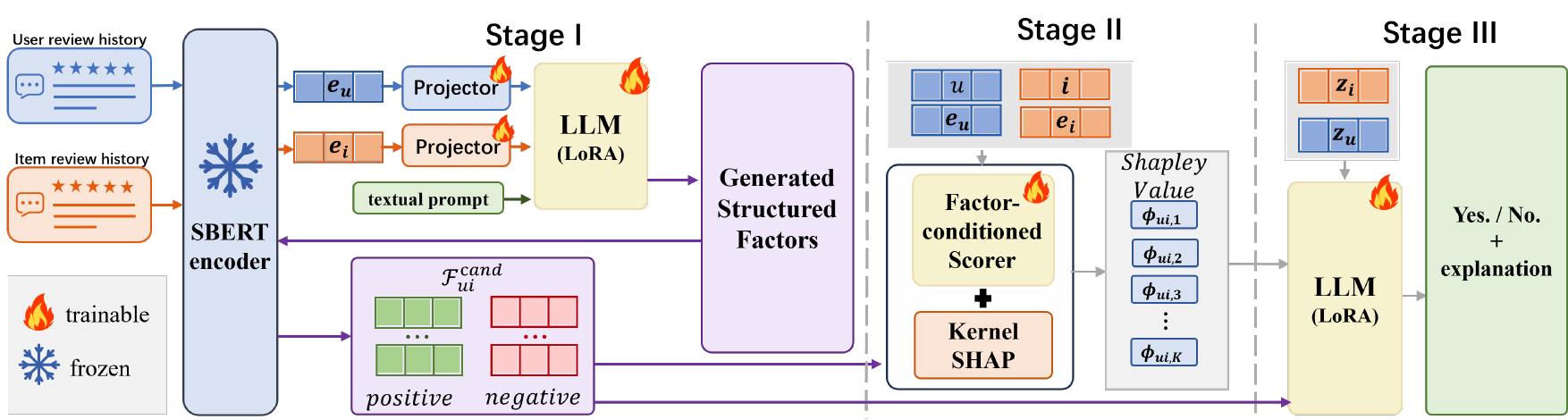}
    \caption{Overview of the proposed SPA framework.}
    \label{fig:framework}
\end{figure*}

\subsection{Framework Overview}

As illustrated in Figure~\ref{fig:framework}, SPA consists of three stages. In Stage I, SPA generates positive and negative structured preference factors from the observable user--item context. Each factor represents a fine-grained user attitude toward a specific aspect of the target item and serves as a shared semantic unit for the subsequent stages. In Stage II, SPA uses Shapley values to quantify the interaction-specific importance of each factor in supporting the recommendation prediction. In Stage III, SPA selects the top-ranked factors based on their Shapley values and incorporates their semantic representations and attribution signals into an LLM for preference prediction and explanation generation.

\vspace{-1ex}
\subsection{Stage I: Structured Factor Generation}
\subsubsection{Structured Factor Definition}
\begin{figure}[t]
    \centering
    \includegraphics[
        width=\columnwidth,
    ]{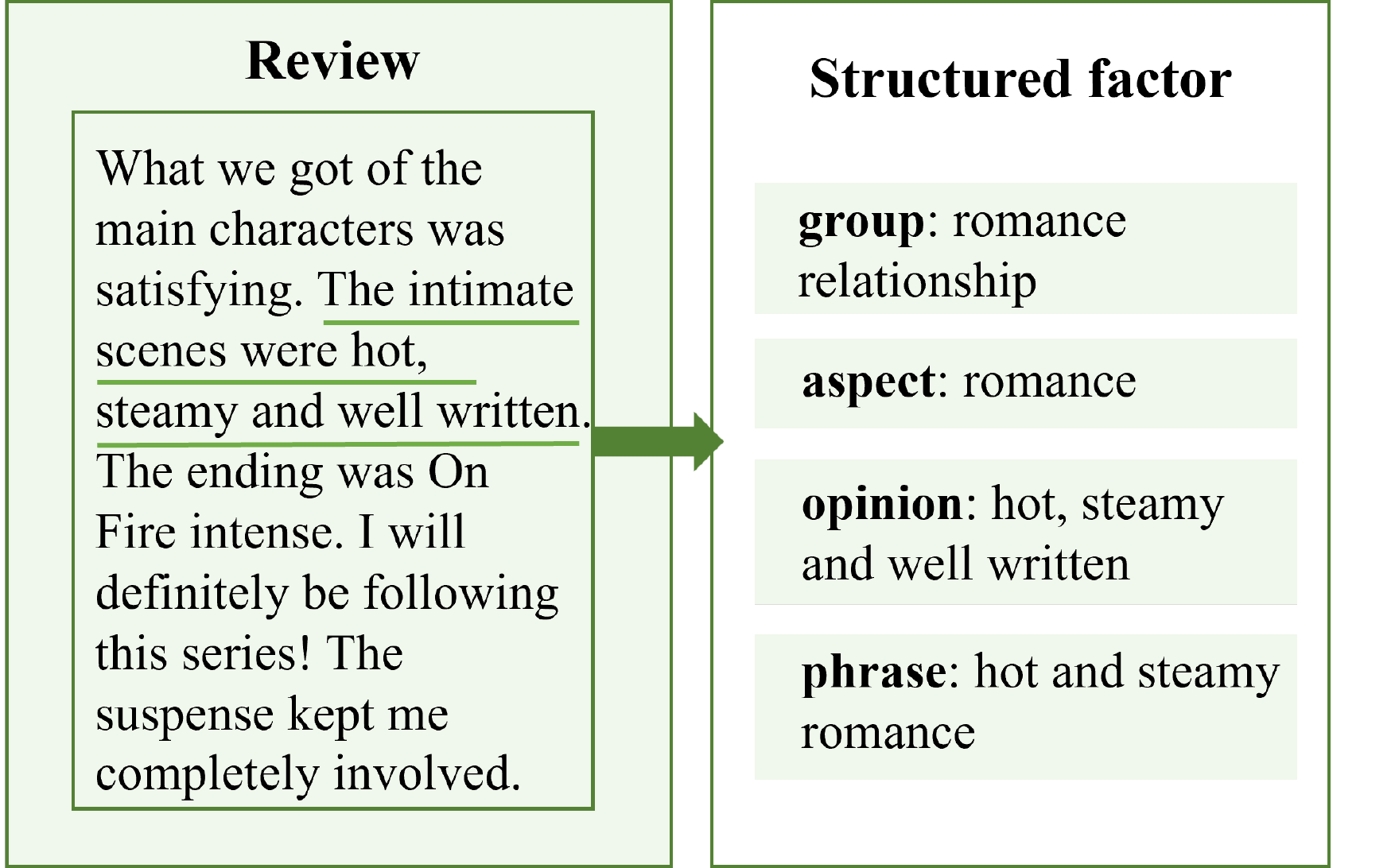}
    \caption{Illustration of a structured preference factor extracted
    from a review.}
    \label{fig:structured_factor_example}
    \vspace{-2ex}
\end{figure}

To enable interaction-specific attribution at the preference-factor level, we organize fine-grained preference information into structured factors that preserve both the hierarchical semantics of item properties and the corresponding user attitudes as illustrated in Figure \ref{fig:structured_factor_example}. For a user--item interaction $(u,i)$, the $k$-th structured factor is defined as \begin{equation} f_k = \left( g_k, a_k, o_k, \rho_k, \ell_k \right), \label{eq:structured_factor} \end{equation} where $g_k$ denotes a coarse-grained aspect group, $a_k$ denotes a specific aspect, $o_k$ denotes the opinion toward that aspect, $\rho_k \in \{\mathrm{positive},\mathrm{negative}\}$ denotes its semantic polarity, and $\ell_k$ denotes a concise phrase expressing the complete preference.
For a target interaction $(u,i)$, the candidate factor set is denoted by \begin{equation} 
\mathcal{F}_{ui}^{\mathrm{cand}} = \mathcal{F}_{ui}^{\mathrm{cand},+} \cup \mathcal{F}_{ui}^{\mathrm{cand},-} = \left\{ f_1,\ldots,f_{K_{ui}} \right\}, \label{eq:candidate_factor_set} 
\end{equation} 
where $\mathcal{F}_{ui}^{\mathrm{cand},+}$ and $\mathcal{F}_{ui}^{\mathrm{cand},-}$ contain factors expressing positive and negative attitudes, respectively.

\subsubsection{Structured Factor Generation}
We next generate the structured factors from the observable user--item context. Given the interaction histories $\mathcal{H}_{u}$ and $\mathcal{H}_{i}$, a frozen SBERT encoder $E_{s}$ first encodes the historical reviews, and the resulting embeddings are averaged to obtain the user and item semantic representations: \begin{equation} 
\begin{aligned}
    \mathbf{e}_{u} &= \frac{1}{|\mathcal{H}_{u}|} \sum_{(j,x_{uj})\in\mathcal{H}_{u}} E_{s}(x_{uj}), \\ \mathbf{e}_{i} &= \frac{1}{|\mathcal{H}_{i}|} \sum_{(v,x_{vi})\in\mathcal{H}_{i}} E_{s}(x_{vi}). \label{eq:user_item_semantic_embeddings}
\end{aligned} \end{equation} The resulting representations are mapped into the hidden space of the LLM-based factor generator through learnable projectors, yielding the continuous user and item prefix tokens $\mathbf{z}_{u}=\mathcal{P}_{u}(\mathbf{e}_{u})$ and $\mathbf{z}_{i}=\mathcal{P}_{i}(\mathbf{e}_{i})$. The generator additionally receives a textual prompt $\pi_{ui}^{\mathrm{fac}}$ containing the available item metadata, factor-generation instructions, and the required structured output format. Conditioned on the continuous prefix tokens and textual prompt, the generator produces the positive and negative candidate factor sets: \begin{equation} \left( \mathcal{F}_{ui}^{\mathrm{cand},+}, \mathcal{F}_{ui}^{\mathrm{cand},-} \right) = \mathcal{G}_{\theta} \left( \mathbf{z}_{u}, \mathbf{z}_{i}, \pi_{ui}^{\mathrm{fac}} \right). \label{eq:structured_factor_generation} \end{equation} Specifically, the generator produces a serialized structured sequence, which is parsed according to the predefined schema to recover the individual candidate factors. To train the generator $\mathcal{G}_{\theta}$, we derive reference positive and negative factors from the target review $x_{ui}$ associated with each training interaction. The reference factors are serialized into a structured target sequence $\mathbf{s}_{ui}^{\mathrm{ref}} = (s_{ui,1}^{\mathrm{ref}},\ldots,s_{ui,T_{ui}}^{\mathrm{ref}})$. The generator is optimized using the autoregressive objective \begin{equation} \mathcal{L}_{\mathrm{fac}} = - \sum_{(u,i)\in\mathcal{D}_{\mathrm{train}}} \sum_{\tau=1}^{T_{ui}} \log P_{\theta} \left( s_{ui,\tau}^{\mathrm{ref}} \mid \mathbf{s}_{ui,<\tau}^{\mathrm{ref}}, \mathbf{z}_{u}, \mathbf{z}_{i}, \pi_{ui}^{\mathrm{fac}} \right). \label{eq:factor_generation_loss} \end{equation} The target review and its derived reference factors are used only as training supervision and are unavailable during inference.

\subsubsection{Structured Factor Encoding} 
After generation, each structured factor is mapped into a unified semantic representation shared by the factor-conditioned scorer in Stage II and the final LLM in Stage III. Specifically, its aspect group, aspect, opinion, and factor phrase are separately encoded using the frozen SBERT encoder. The representation of factor $f_k$ is computed as \begin{equation} \mathbf{q}_{k} = \alpha_{g}E_{s}(g_k) + \alpha_{a}E_{s}(a_k) + \alpha_{o}E_{s}(o_k) + \alpha_{\ell}E_{s}(\ell_k), \label{eq:factor_representation} \end{equation} where $\alpha_{g}$, $\alpha_{a}$, $\alpha_{o}$, and $\alpha_{\ell}$ are fixed weighting coefficients. Larger weights are assigned to the opinion and factor phrase to emphasize the specific preference semantics, while the aspect and aspect group retain broader property information. The semantic polarity $\rho_k$ is preserved separately and determines whether the factor belongs to $\mathcal{F}_{ui}^{\mathrm{cand},+}$ or $\mathcal{F}_{ui}^{\mathrm{cand},-}$.

\subsection{Stage II: Interaction-Specific Factor Attribution} Building on the candidate factors and their semantic representations obtained in Stage I, we quantify the contribution of each factor to the prediction for a specific user--item interaction. To efficiently evaluate different factor coalitions, we introduce a lightweight factor-conditioned preference scorer as the attribution proxy. For any
coalition $S \subseteq \mathcal{F}_{ui}^{\mathrm{cand}}$, the scorer
separately aggregates the positive and negative factors in $S$ and
combines them with the user and item identifiers and semantic
representations to predict a rating:
\begin{equation}
    \widehat{r}_{ui}^{S}
    =
    R_{\psi}
    \left(
        u,i,\mathbf{e}_u,\mathbf{e}_i,S
    \right).
    \label{eq:factor_conditioned_scoring}
\end{equation} 

The scorer is trained using the full candidate factor set generated
for each interaction. Denoting its full-factor prediction by
$\widehat{r}_{ui}^{\mathrm{full}}
=R_{\psi}(u,i,\mathbf{e}_u,\mathbf{e}_i,
\mathcal{F}_{ui}^{\mathrm{cand}})$, we optimize its parameters by
minimizing the rating prediction error:
\begin{equation}
    \mathcal{L}_{\mathrm{score}}
    =
    \frac{1}{|\mathcal{D}|}
    \sum_{(u,i)\in\mathcal{D}}
    \left(
        \widehat{r}_{ui}^{\mathrm{full}}-r_{ui}
    \right)^2.
    \label{eq:scorer_loss}
\end{equation}

After training, the scorer is used to evaluate how strongly different
factor coalitions support the full-factor prediction. Specifically,
the payoff of a coalition $S$ is defined as
\begin{equation}
    v_{ui}(S)
    =
    -
    \left|
        \widehat{r}_{ui}^{S}
        -
        \widehat{r}_{ui}^{\mathrm{full}}
    \right|.
    \label{eq:coalition_payoff}
\end{equation}
A higher payoff indicates that the retained factors provide stronger
support for the prediction obtained from the full candidate factor
set. Treating each structured preference factor as a player, we define
the Shapley attribution of factor $f_k$ as
\begin{equation}
\begin{aligned}
    \phi_{ui,k}
    =
    \sum_{S \subseteq
    \mathcal{F}_{ui}^{\mathrm{cand}}\setminus\{f_k\}}
    &\frac{
        |S|!\left(K_{ui}-|S|-1\right)!
    }{
        K_{ui}!
    } \\
    &\cdot
    \left[
        v_{ui}(S\cup\{f_k\})-v_{ui}(S)
    \right],
\end{aligned}
    \label{eq:factor_shapley}
\end{equation}
where $K_{ui}=|\mathcal{F}_{ui}^{\mathrm{cand}}|$. We use Kernel
SHAP~\cite{shap} to estimate the attribution values
without exhaustively enumerating all possible coalitions.

Notably, semantic polarity and Shapley sign characterize two different
properties of a factor. Semantic polarity indicates whether the factor
expresses a favorable or unfavorable preference, whereas the Shapley
sign indicates whether adding the factor strengthens or weakens a
coalition's support for the full-factor prediction. 

\subsection{Stage III: Attribution-Guided Joint Generation}

Rather than using factor attribution only as a post-hoc analysis
result, we incorporate it into the final LLM as an
interaction-specific conditioning signal. Based on the resulting
Shapley attributions, we select a set of top-ranked factors
$\mathcal{F}_{ui}^{\mathrm{sel}}$ for each user--item interaction.

We first reuse the trained preference scorer to derive a sample-level
interaction representation conditioned on the selected factor set:
\begin{equation}
\begin{aligned}
    \mathbf{h}_{ui}
    &=
    H_{\psi}
    \left(
        u,i,\mathbf{e}_u,\mathbf{e}_i,
        \mathcal{F}_{ui}^{\mathrm{sel}}
    \right), \\
    \mathbf{z}_{ui}^{h}
    &=
    P_h(\mathbf{h}_{ui}),
\end{aligned}
    \label{eq:factor_conditioned_interaction_token}
\end{equation}
where $H_{\psi}$ denotes the hidden representation produced by the
factor-conditioned scorer and $P_h$ is a learnable projector. The
resulting token $\mathbf{z}_{ui}^{h}$ summarizes the overall
relationship among the user, item, and selected factors for the
current interaction.

The selected factors and their signed Shapley attributions are then
incorporated through both continuous and textual conditioning. For
each selected factor $f_k$, we combine its unified semantic
representation $\mathbf{q}_k$ with its normalized signed attribution
$\widetilde{\phi}_{ui,k}$:
\begin{equation}
    \mathbf{z}_{ui,k}^{f}
    =
    \operatorname{LayerNorm}
    \left(
        P_f(\mathbf{q}_k)
        +
        P_{\phi}(\widetilde{\phi}_{ui,k})
    \right),
    \label{eq:attribution_enhanced_factor_token}
\end{equation}
where $P_f$ and $P_{\phi}$ are learnable projectors. This additive
fusion jointly conveys the semantic content of the factor and its
interaction-specific attribution strength.

In parallel, the textual prompt presents the same selected factors
through their structured fields. Semantic polarity determines whether
a factor is organized as a liked or disliked preference, while its
Shapley attribution is expressed through a qualitative strength,
direction, and signed numerical value. The prompt instructs the model
to use these fields as evidence while generating a natural-language
explanation rather than directly reproducing the structured labels.

The continuous prefix of the final LLM consists of the user token,
item token, sample-level interaction token, and attribution-enhanced
factor tokens:
\begin{equation}
    \mathbf{Z}_{ui}
    =
    \operatorname{Concat}
    \left(
        \mathbf{z}_u,
        \mathbf{z}_i,
        \mathbf{z}_{ui}^{h},
        \left(
            \mathbf{z}_{ui,k}^{f}
        \right)_{f_k\in\mathcal{F}_{ui}^{\mathrm{sel}}}
    \right).
    \label{eq:final_continuous_prefix}
\end{equation}

Conditioned on the continuous prefix and textual prompt, the final LLM
jointly generates the recommendation decision and explanation as a
single sequence in the form \texttt{Yes./No. + explanation}. Given the
target sequence
$Y_{ui}=(y_{ui,1},\ldots,y_{ui,T})$, the model is optimized using
\begin{equation}
    \mathcal{L}_{\mathrm{joint}}
    =
    -\sum_{\tau=1}^{T}
    w_{\tau}
    \log
    P_{\omega}
    \left(
        y_{ui,\tau}
        \mid
        y_{ui,<\tau},
        \mathbf{Z}_{ui},
        \pi_{ui}^{\mathrm{joint}}
    \right),
    \label{eq:joint_generation_loss}
\end{equation}
where $\pi_{ui}^{\mathrm{joint}}$ denotes the textual prompt. The first
decision token is assigned a larger weight than the explanation tokens
to balance preference prediction and language generation. During
inference, the preference probability is obtained by normalizing the
\texttt{Yes} and \texttt{No} logits at the first output position, while
the remaining tokens form the natural-language explanation. The final
LLM is warm-started from the trained factor generator and adapted using
LoRA, with the newly introduced projection modules and task-specific
parameters optimized jointly.

\section{Experiments}
In this section, we present the experimental results and related analyses. We begin by introducing the experimental settings. Next, we compare SPA with representative traditional and LLM-based methods on recommendation prediction and explanation generation, and analyze its performance across different datasets. Finally, we investigate the contributions of SPA's main components through ablation studies, together with additional attribution analyses and case studies.

\subsection{Experimental Setup}

\paragraph{Datasets.}
We construct our datasets from existing user-review datasets, namely Amazon Kindle Store \cite{revisiting}, and TripAdvisor Hotels.
They cover e-books, and hotels respectively. The Amazon Kindle dataset is derived from the Amazon
Review Data~\cite{amazon}, whereas TripAdvisor Hotels is based on the
dataset released with NETE~\cite{nete}. Each interaction contains a
user ID, an item ID, a numeric rating, an item title, a reference
explanation, and a set of positive and negative structured factors. Table~\ref{tab:dataset_statistics} summarizes the dataset
statistics.

For Amazon Kindle, we chronologically split the
interactions of each user, taking the latest interaction as the test
sample, the second latest as the validation sample, and the remainder
as training data\cite{hierarchical}. Since reliable timestamps are unavailable for most
TripAdvisor records, we instead employ a fixed-seed user-level random
leave-one-out split. We further convert the ratings into binary
recommendation labels using dataset-specific thresholds. For TripAdvisor, an interaction is assigned \(y_{ui}=1\) when
\(r_{ui}\geq 4\) and \(y_{ui}=0\) otherwise. For Amazon Kindle, the
label is defined as \(y_{ui}=1\) when \(r_{ui}=5\) and \(y_{ui}=0\)
otherwise. These thresholds are adopted to alleviate the imbalance
between the two recommendation classes.

\begin{table}[t]
    \centering
    \small
    \setlength{\tabcolsep}{3pt}
    \begin{tabular}{llllcc}
        \hline
        Dataset
        & Users
        & Items
        & Inter.
        & Pos.\ factors
        & Neg.\ factors \\
        \hline
        Amazon Kindle
        & 2,475
        & 3,063
        & 136,268
        & 3.42
        & 0.44 \\
        TripAdvisor
        & 3,891
        & 2,661
        & 123,878
        & 3.94
        & 1.76 \\
        \hline
    \end{tabular}
    \caption{Statistics of the two datasets. Pos.\ and Neg.\ factors
    denote the average numbers of positive and negative structured
    preference factors per interaction.}
    \label{tab:dataset_statistics}
\end{table}

\paragraph{Baselines.}
We compare our framework with representative baselines for
recommendation prediction and explanation generation.

\noindent\textbf{Recommendation baselines.}
\begin{itemize}
    \setlength{\itemsep}{1pt}
    \setlength{\parskip}{0pt}
    \setlength{\parsep}{0pt}

    \item \textbf{MF}~\cite{mf} is a classical
    collaborative filtering method that learns latent user and item
    embeddings through matrix factorization.

    \item \textbf{LightGCN}~\cite{lightgcn} models user--item
    interactions by propagating embeddings over the interaction graph
    with simplified graph convolution.

    \item \textbf{SASRec}~\cite{sasrec} models users' historical
    interaction sequences with self-attention to capture sequential
    preference patterns for recommendation.
    
    \item \textbf{TALLRec}~\cite{tallrec} reformulates
    recommendation as an instruction-following task and adapts an LLM
    through instruction tuning.

    \item \textbf{CoLLM}~\cite{collm} projects
    collaborative user and item embeddings into the LLM representation space.

    \item \textbf{BinLLM}~\cite{binllm} converts collaborative
    embeddings into text-like binary sequences that can be directly processed by the LLM for recommendation.

\end{itemize}

\noindent\textbf{Explanation baselines.}
\begin{itemize}
    \setlength{\itemsep}{1pt}
    \setlength{\parskip}{0pt}
    \setlength{\parsep}{0pt}

    \item \textbf{CER}~\cite{cer} introduces a
    coherence objective to improve consistency between rating
    prediction and generated explanations.

    \item \textbf{ERRA}~\cite{erra} incorporates
    personalized review retrieval and aspect-aware representations
    into explanation generation.

    \item \textbf{PETER}~\cite{peter} employs a personalized
    Transformer to jointly perform rating prediction and explanation
    generation.

    \item \textbf{PEPLER}~\cite{pepler} adapts a pretrained
    language model through personalized prompt learning.

    \item \textbf{MAPLE}~\cite{maple} models multiple aspect-level
    preference cues to guide personalized explanation generation.
\end{itemize}

\begin{table*}[t]
    \centering
    \small
    \setlength{\tabcolsep}{2.7pt}
    \begin{tabular}{lccccc|ccccc}
        \hline
        \multirow{2}{*}{Method}
        & \multicolumn{5}{c|}{Amazon Kindle}
        & \multicolumn{5}{c}{TripAdvisor} \\
        \cline{2-11}
        & BLEU-4
        & ROUGE-L-F
        & Pos.\ FMR
        & Neg.\ FMR
        & Overall FMR
        & BLEU-4
        & ROUGE-L-F
        & Pos.\ FMR
        & Neg.\ FMR
        & Overall FMR \\
        \hline
        CER
        & 13.03 & 40.35 & 28.45 & 17.06 & 27.01
        & 7.60 & \underline{33.74} & 32.43 & 15.61 & 27.36 \\
        ERRA
        & 12.95 & 40.75 & 29.05 & 15.76 & 27.37
        & 7.58 & \textbf{33.80} & 32.89 & 16.16 & 27.85 \\
        PETER
        & 12.57 & 40.33 & 28.88 & 15.84 & 27.23
        & 7.45 & 33.45 & 33.51 & 15.72 & 28.15 \\
        PEPLER
        & \textbf{15.28} & \underline{41.22} & 29.79 & 14.72 & 27.89
        & \textbf{9.42} & 31.45 & 26.38 & 9.76 & 21.37 \\
        MAPLE
        & 6.91 & 35.77 & 25.27 & 14.98 & 23.91
        & 3.52 & 28.42 & 31.77 & 15.44 & 26.83 \\
        \hline
        SPA (Llama-3.2-3B)
        & 13.83 & \textbf{41.42} & \underline{31.47} & \underline{17.66} & \underline{29.72}
        & 7.71 & 33.58 & \textbf{37.02} & \textbf{16.95} & \textbf{30.97} \\
        SPA (Qwen3.5-4B)
        & \underline{15.05} & 41.17 & \textbf{31.82} & \textbf{17.84} & \textbf{30.05}
        & \underline{9.28} & 33.27 & \underline{36.15} & \underline{16.36} & \underline{30.18} \\
        \hline
    \end{tabular}
    \caption{Explanation performance on Amazon Kindle and TripAdvisor (\%).
    The best and second-best results are highlighted in bold and
    underlined, respectively.}
    \label{tab:explanation_performance}
\end{table*}

\paragraph{Evaluation Metrics.}\mbox{}\par

\noindent\textbf{Recommendation metrics.}
We evaluate recommendation performance using the Area Under the ROC
Curve (AUC) and accuracy (ACC). AUC measures the model's overall
ability to distinguish between the two preference classes across
different classification thresholds, while ACC reports the proportion
of interactions whose binary preference labels are predicted
correctly.

\noindent\textbf{Explanation metrics.}
Following previous work on explanation generation, we evaluate the
generated explanations from two perspectives: text quality and
explainability. For text quality, we report BLEU-4~\cite{bleu} and
ROUGE-L-F~\cite{lin2004rouge}. BLEU is precision-oriented, whereas
ROUGE is recall-oriented; both measure the lexical overlap between
the generated explanations and the reference explanations. For explainability, we use Feature Matching Ratio (FMR) ~\cite{li2020generate}. Positive and negative FMR (Pos.\ FMR and Neg.\ FMR) measure the coverage of positive-reference and negative-reference aspects in the generated explanations, respectively.

\paragraph{Implementation Details.}
We implement SPA with Llama-3.2-3B-Instruct and Qwen3.5-4B as the
LLM backbones. User, item, and factor-field representations are
encoded offline using a frozen all-MiniLM-L6-v2 encoder. User and item
representations are obtained by mean pooling the explanation
embeddings in their training histories, while the group, aspect,
opinion, and phrase embeddings of each factor are combined using a
fixed weighted sum. Both the factor generator and the final LLM are
adapted with LoRA and trained with AdamW for at most four epochs, using
learning rates of \(1.5\times10^{-5}\) and \(5\times10^{-5}\),
respectively. The final LLM is initialized from the trained factor
generator.

The factor-conditioned scorer uses 64-dimensional user and item ID
embeddings and a three-layer MLP with hidden dimensions
\(512\), \(256\), and \(128\). Positive and negative factor
representations are aggregated separately, and the scorer is optimized
with rating regression loss. We estimate factor attributions using
KernelSHAP, with the full-factor prediction as the reference and an
all-zero factor mask as the background. Within each interaction, factors are ranked in descending order of signed Shapley value, and at most \(K=5\) factors are provided
to the final LLM. Shapley values are normalized by the maximum absolute
value among the selected factors. The decision-token loss weight is set
to \(w=3\), while all explanation tokens retain unit weight. Greedy
decoding is used during inference. 

\begin{table}[t]
    \centering
    \small
    \setlength{\tabcolsep}{12pt}
    \begin{tabular}{lrrrr}
        \toprule
        \multirow{2}{*}{Method}
        & \multicolumn{2}{c}{Amazon Kindle}
        & \multicolumn{2}{c}{TripAdvisor} \\
        \cmidrule(lr){2-3}
        \cmidrule(lr){4-5}
        & AUC & ACC
        & AUC & ACC \\
        \midrule

        \multicolumn{5}{c}{\textit{Non-LLM-Based}} \\
        \midrule
        MF
        & 74.11 & 72.78
        & 69.16 & 76.72 \\
        LightGCN
        & 74.71 & 73.45
        & 69.23 & 78.44 \\
        SASRec
        & 69.07 & 68.31
        & 64.64 & 76.94 \\
        \midrule

        \multicolumn{4}{c}{\textit{Llama-Based}} \\
        \midrule
        TALLRec
        & 73.56 & 68.38
        & 67.03 & 78.41 \\
        CoLLM
        & 78.35 & 72.78
        & 70.73 & 79.02 \\
        BinLLM
        & 75.24 & 73.30
        & 73.14 & 78.82 \\
        \textbf{SPA}
        & \textbf{81.85} & \textbf{75.09}
        & \textbf{74.82} & \textbf{79.70} \\
        \midrule

        \multicolumn{4}{c}{\textit{Qwen-Based}} \\
        \midrule
        TALLRec
        & 74.80 & 68.90
        & 67.13 & 78.56 \\
        CoLLM
        & 75.85 & 71.29
        & 69.27 & 78.95 \\
        BinLLM
        & 76.28 & 71.95
        & 72.88 & 78.47 \\
        \textbf{SPA}
        & \textbf{80.90} & \textbf{74.69}
        & \textbf{75.07} & \textbf{79.47} \\
        \bottomrule
    \end{tabular}
    \caption{Recommendation performance on Amazon Kindle and
    TripAdvisor in terms of AUC and ACC (\%). Bold 
    values denote the best results, respectively.}
    \label{tab:recommendation_performance}
\end{table}

\begin{figure*}[!t]
    \centering
    \begin{minipage}[t]{0.49\textwidth}
        \centering
        \includegraphics[width=\linewidth]
        {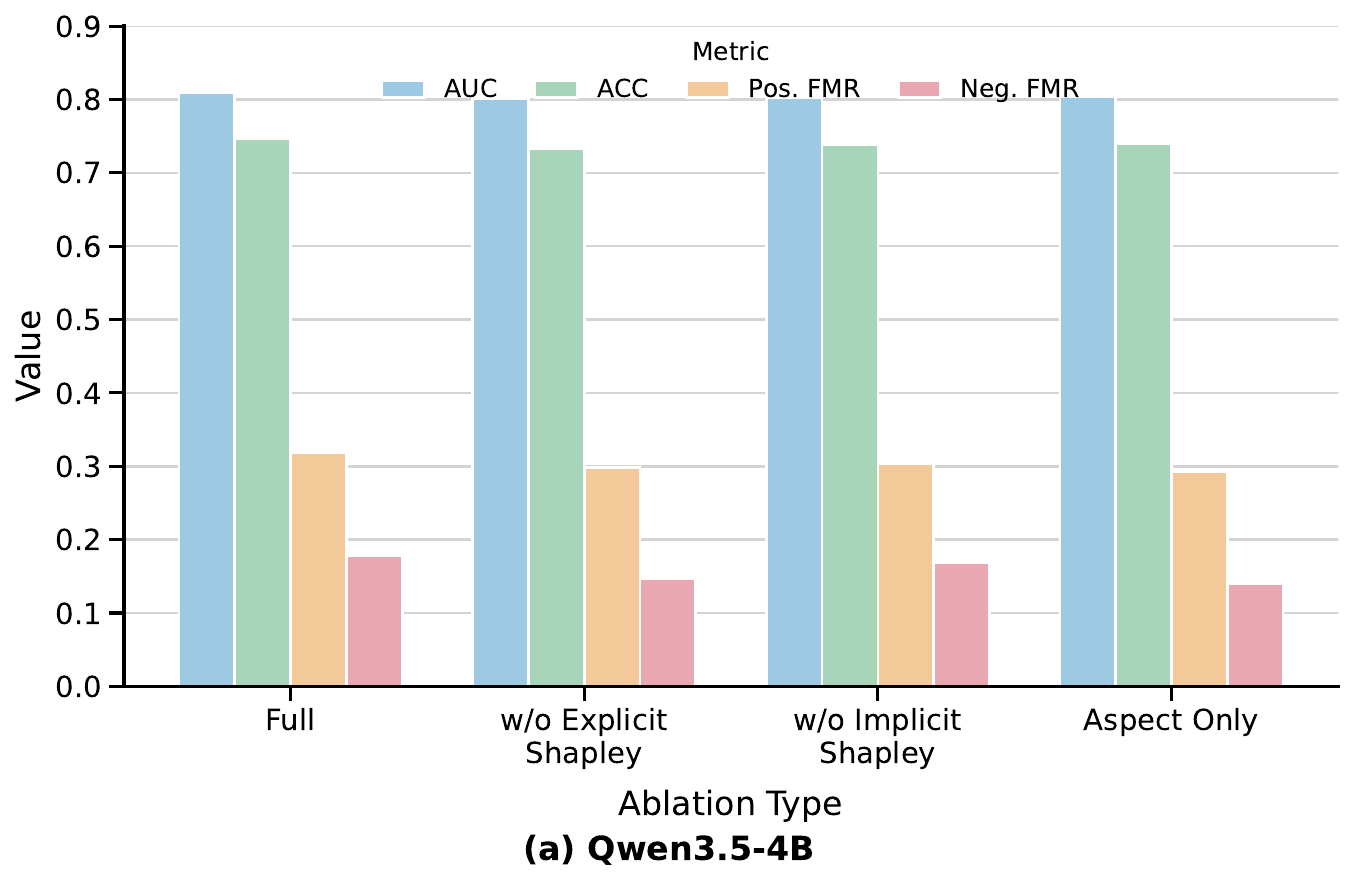}
    \end{minipage}
    \hfill
    \begin{minipage}[t]{0.49\textwidth}
        \centering
        \includegraphics[width=\linewidth]
        {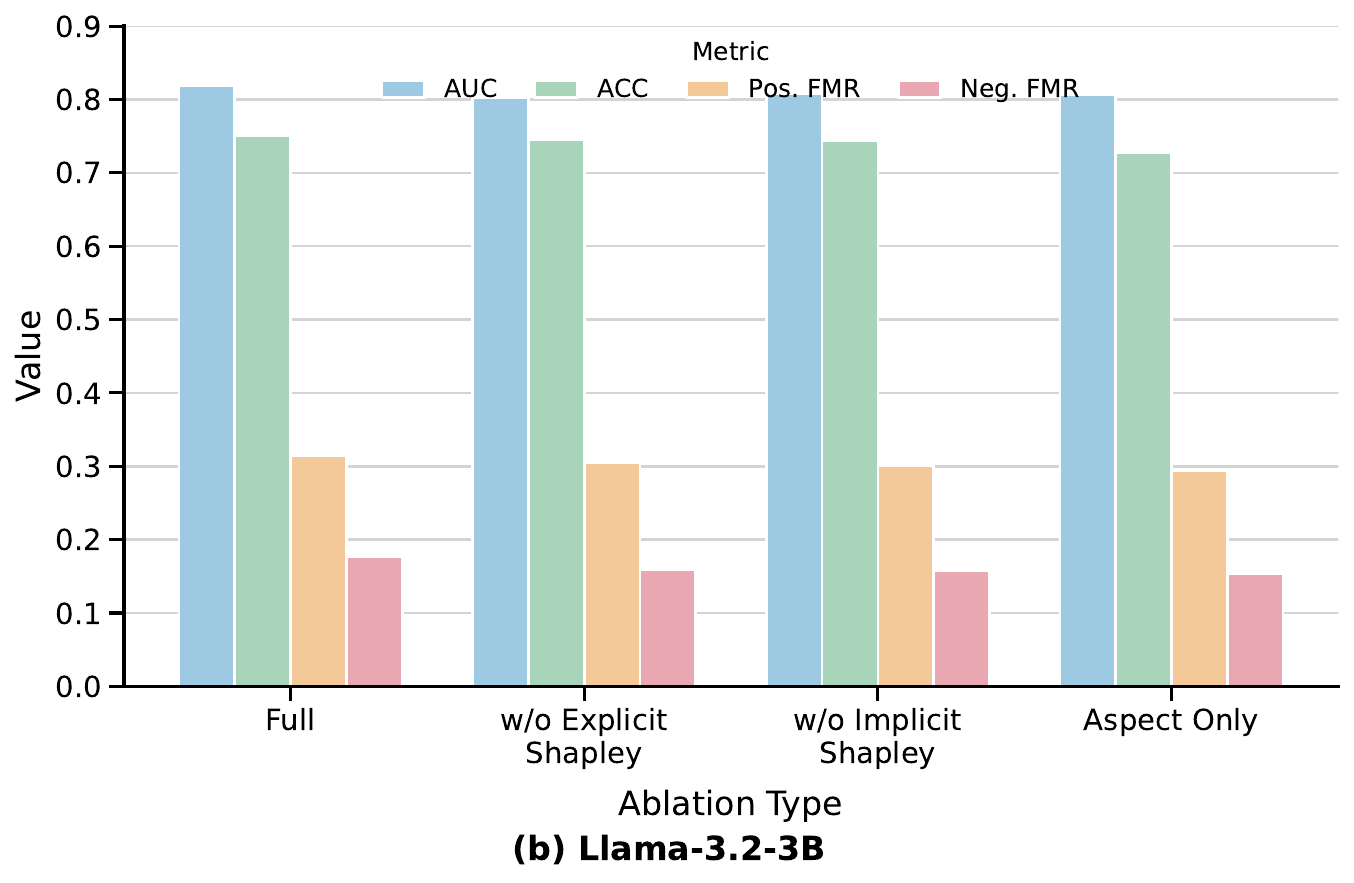}
    \end{minipage}
    \caption{Ablation results on Amazon Kindle using Qwen3.5-4B
    and Llama-3.2-3B. Full denotes the complete SPA.}
    \label{fig:ablation_results}
\end{figure*}

\begin{figure*}[!t]
    \centering
    \includegraphics[
        width=0.96\textwidth,
        trim={3mm 2mm 3mm 4mm},
        clip
    ]{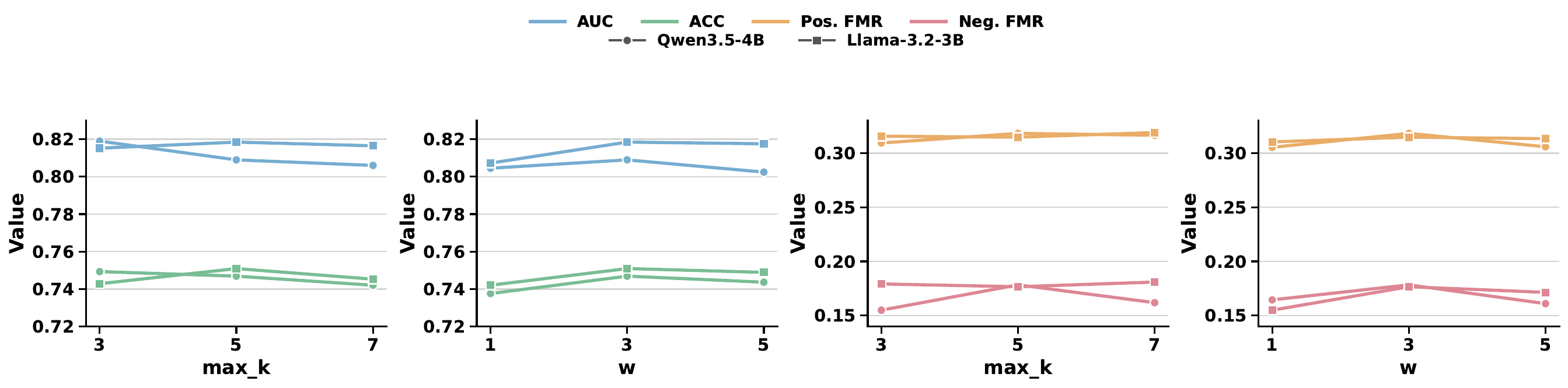}
    \vspace{-2mm}
    \caption{Sensitivity of SPA to the maximum number of selected
    factors \(K\) and the decision-token loss weight \(w\) on Amazon
    Kindle. The left two panels report recommendation performance, while
the right two panels report positive and negative factor matching.}
    \label{fig:parameter_analysis}
    
\vspace{-2ex}
\end{figure*}

\subsection{Overall Performance}

\paragraph{Explanation Performance.}
Table~\ref{tab:explanation_performance} compares SPA with representative explanation-generation baselines. SPA shows a clear and consistent advantage on FMR, which directly measures whether the generated explanation captures the preference factors relevant to the target interaction. Across both datasets, the two SPA variants rank first and second on Pos.\ FMR, Neg.\ FMR, and Overall FMR. Compared with the strongest baseline, the best Overall FMR is improved by 7.74\% on Amazon Kindle and 10.02\% on TripAdvisor. The simultaneous gains in positive and negative FMR indicate that SPA captures both favorable and unfavorable evidence, producing explanations that more completely reflect the preference structure of each user--item interaction.

The results also highlight the distinction between lexical overlap and preference alignment. For instance, PEPLER achieves the highest BLEU-4 on both datasets, yet its Overall FMR is notably lower than that of SPA, especially on TripAdvisor. This suggests that greater surface-level similarity to reference explanations does not necessarily imply better recovery of interaction-relevant preference evidence. In contrast, SPA substantially improves factor matching while remaining competitive on BLEU-4 and ROUGE-L-F. Moreover, the consistent FMR advantage under both Llama and Qwen indicates that the improvement stems primarily from structured preference modeling and interaction-specific attribution, rather than from a particular LLM backbone.

\paragraph{Recommendation Performance.}

Table~\ref{tab:recommendation_performance} compares SPA with representative non-LLM- and LLM-based methods for binary preference prediction. SPA consistently achieves the best AUC and ACC across both datasets and backbone settings. In contrast, the strongest baseline varies across datasets and metrics: CoLLM performs well on Amazon Kindle, whereas BinLLM is more competitive in AUC on TripAdvisor, suggesting that different forms of collaborative information are sensitive to the underlying data characteristics. SPA remains consistently effective under both Llama and Qwen backbones, indicating that its gains are not tied to a particular language model. The improvements in AUC further suggest that structured preference factors and interaction-specific attribution provide informative signals for distinguishing positive and negative user preferences. Overall, these results show that SPA can jointly support explanation generation while maintaining robust recommendation performance across domains and backbone choices.

\subsection{Ablation Study}

To verify the necessity of SPA's key components, we construct three
ablated variants targeting structured factor semantics and the explicit
and implicit use of Shapley attribution. \textit{Aspect Only} retains
only aspect labels to examine whether the complete factor structure,
including hierarchical and opinion-level information, provides
additional value beyond isolated aspects. \textit{w/o Explicit Shapley
Guidance} removes Shapley values from the textual prompt and replaces
attribution-based factor selection and ordering with random selection
and ordering, thereby evaluating whether explicit attribution cues help
the LLM focus on interaction-relevant preferences. \textit{w/o Implicit
Shapley Conditioning} removes the sample-level interaction token and
the Shapley-projected component in each factor representation to test
the contribution of attribution-aware continuous signals to
recommendation and explanation generation.

As shown in Figure~\ref{fig:ablation_results}, the complete SPA achieves best performance across recommendation and explanation metrics under both backbones. Among the ablated variants, \textit{Aspect Only} generally
causes the most evident degradation in preference-factor matching,
especially for negative preferences, indicating that isolated aspects
cannot fully preserve opinion-level and polarity-specific semantics.
Removing either explicit or implicit Shapley guidance also weakens
overall performance, with larger effects on FMR than on AUC and ACC.
This suggests that attribution guidance mainly improves the alignment
between generated explanations and interaction-specific preference
evidence while maintaining recommendation accuracy. Although the
relative effects of the two Shapley variants vary slightly across
backbones, their consistent degradation confirms the complementary
roles of explicit factor guidance and implicit attribution-aware
conditioning.

\subsection{Parameter Analysis}

We further analyze the sensitivity of SPA to the maximum number of
selected factors \(K\) and the decision-token loss weight \(w\), as
shown in Figure~\ref{fig:parameter_analysis}. Across both backbones,
SPA remains relatively stable under different values of \(K\), while
\(K=5\) provides the most balanced performance between recommendation
prediction and preference-factor matching. Increasing or decreasing
the number of factors may benefit individual metrics, but does not
produce consistent gains across the two tasks. For the decision-token
weight, \(w=3\) achieves the strongest overall results, whereas either
a smaller or larger weight leads to varying degrees of degradation.
We therefore adopt \(K=5\) and \(w=3\) as the default settings in the
main experiments.

\vspace{-2ex}
\section{Conclusion}

We presented SPA, a Structured Preference Attribution framework for LLM-based explainable recommendation. SPA generates fine-grained structured preference factors, estimates their interaction-specific support using a factor-conditioned scorer and Shapley attribution, and incorporates factor semantics, attribution signals, and interaction representations into an LLM for joint recommendation and explanation generation. Experiments on two review-based datasets show that SPA improves both recommendation performance and explanation quality, while ablation and attribution analyses confirm the effectiveness of its key components.

\section*{Acknowledgments}
This work was supported in part by the New Generation Artificial Intelligence–National Science and Technology Major Project (Grant No. 2025ZD0122601), the National Natural Science Foundation of China (Grant Nos. 62506348 and 62406141), the Natural Science Foundation of Anhui Province (Grant No. 2508085QF211), the Fundamental Research Funds for the Central Universities (Grant No. WK2292026001), the CCF-1688 Yuanbao Cooperation Fund (Grant No. CCF-Alibaba2026001), the iFLYTEK Project, and the China Postdoctoral Science Foundation (Grant Nos. 2025M784335 and GZC20252640).

\bibliography{aaai2027}

@inproceedings{lightgcn,
  title={{LightGCN}: Simplifying and Powering Graph Convolution Network for Recommendation},
  author={He, Xiangnan and Deng, Kuan and Wang, Xiang and Li, Yan and Zhang, Yongdong and Wang, Meng},
  booktitle={Proceedings of the 43rd International ACM SIGIR Conference on Research and Development in Information Retrieval},
  pages={639--648},
  year={2020}
}

@inproceedings{sasrec,
  title={Self-attentive sequential recommendation},
  author={Kang, Wang-Cheng and McAuley, Julian},
  booktitle={2018 IEEE international conference on data mining (ICDM)},
  pages={197--206},
  year={2018},
  organization={IEEE}
}

@inproceedings{tallrec,
  title={{TALLRec}: An Effective and Efficient Tuning Framework to Align Large Language Model with Recommendation},
  author={Bao, Keqin and Zhang, Jizhi and Zhang, Yang and Wang, Wenjie and Feng, Fuli and He, Xiangnan},
  booktitle={Proceedings of the 17th ACM Conference on Recommender Systems},
  pages={1007--1014},
  year={2023}
}

@article{collm,
  title={{CoLLM}: Integrating Collaborative Embeddings into Large Language Models for Recommendation},
  author={Zhang, Yang and Feng, Fuli and Zhang, Jizhi and Bao, Keqin and Wang, Qifan and He, Xiangnan},
  journal={IEEE Transactions on Knowledge and Data Engineering},
  year={2025},
  publisher={IEEE}
}

@article{pepler,
  title={Personalized Prompt Learning for Explainable Recommendation},
  author={Li, Lei and Zhang, Yongfeng and Chen, Li},
  journal={ACM Transactions on Information Systems},
  volume={41},
  number={4},
  pages={1--26},
  year={2023},
  publisher={ACM}
}

@inproceedings{xrec,
  title={{XRec}: Large Language Models for Explainable Recommendation},
  author={Ma, Qiyao and Ren, Xubin and Huang, Chao},
  booktitle={Findings of the Association for Computational Linguistics: EMNLP 2024},
  pages={391--402},
  year={2024}
}

@inproceedings{binllm,
  title={{BinLLM}: Text-Like Encoding of Collaborative Information in Large Language Models for Recommendation},
  author={Zhang, Yang and Bao, Keqin and Yan, Ming and Wang, Wenjie and Feng, Fuli and He, Xiangnan},
  booktitle={Proceedings of the 62nd Annual Meeting of the Association for Computational Linguistics (Volume 1: Long Papers)},
  pages={9181--9191},
  year={2024}
}

@inproceedings{efm,
  title={Explicit factor models for explainable recommendation based on phrase-level sentiment analysis},
  author={Zhang, Yongfeng and Lai, Guokun and Zhang, Min and Zhang, Yi and Liu, Yiqun and Ma, Shaoping},
  booktitle={Proceedings of the 37th international ACM SIGIR conference on Research \& development in information retrieval},
  pages={83--92},
  year={2014}
}

@inproceedings{mter,
  title={Explainable recommendation via multi-task learning in opinionated text data},
  author={Wang, Nan and Wang, Hongning and Jia, Yiling and Yin, Yue},
  booktitle={The 41st international ACM SIGIR conference on research \& development in information retrieval},
  pages={165--174},
  year={2018}
}

@inproceedings{expansionnet,
  title={Personalized review generation by expanding phrases and attending on aspect-aware representations},
  author={Ni, Jianmo and McAuley, Julian},
  booktitle={Proceedings of the 56th Annual Meeting of the Association for Computational Linguistics (Volume 2: Short Papers)},
  pages={706--711},
  year={2018}
}

@inproceedings{nete,
  title={Towards controllable explanation generation for recommender systems via neural template},
  author={Li, Lei and Chen, Li and Zhang, Yongfeng},
  booktitle={Companion proceedings of the web conference 2020},
  pages={198--202},
  year={2020}
}

@inproceedings{li2020generate,
  title={Generate neural template explanations for recommendation},
  author={Li, Lei and Zhang, Yongfeng and Chen, Li},
  booktitle={Proceedings of the 29th ACM International Conference on Information \& Knowledge Management},
  pages={755--764},
  year={2020}
}

@inproceedings{nrt,
  title={Neural Rating Regression with Abstractive Tips Generation for Recommendation},
  author={Li, Piji and Wang, Zihao and Ren, Zhaochun and Bing, Lidong and Lam, Wai},
  booktitle={Proceedings of the 40th International ACM SIGIR Conference on Research and Development in Information Retrieval},
  pages={345--354},
  year={2017}
}

@inproceedings{peter,
  title={Personalized Transformer for Explainable Recommendation},
  author={Li, Lei and Zhang, Yongfeng and Chen, Li},
  booktitle={Proceedings of the 59th Annual Meeting of the Association for Computational Linguistics and the 11th International Joint Conference on Natural Language Processing (Volume 1: Long Papers)},
  pages={4947--4957},
  year={2021}
}

@inproceedings{bleu,
  title={{BLEU}: A Method for Automatic Evaluation of Machine Translation},
  author={Papineni, Kishore and Roukos, Salim and Ward, Todd and Zhu, Wei-Jing},
  booktitle={Proceedings of the 40th Annual Meeting of the Association for Computational Linguistics},
  pages={311--318},
  year={2002}
}

@inproceedings{lin2004rouge,
  title={{ROUGE}: A Package for Automatic Evaluation of Summaries},
  author={Lin, Chin-Yew},
  booktitle={Text Summarization Branches Out},
  pages={74--81},
  year={2004}
}

@article{mf,
  title={Matrix Factorization Techniques for Recommender Systems},
  author={Koren, Yehuda and Bell, Robert and Volinsky, Chris},
  journal={Computer},
  volume={42},
  number={8},
  pages={30--37},
  year={2009},
  publisher={IEEE}
}

@inproceedings{cer,
  title={The Problem of Coherence in Natural Language Explanations of Recommendations},
  author={Raczy{\'n}ski, Jakub and Lango, Mateusz and Stefanowski, Jerzy},
  booktitle={ECAI 2023},
  pages={1922--1929},
  year={2023},
  publisher={IOS Press}
}

@inproceedings{erra,
  title={Explainable Recommendation with Personalized Review Retrieval and Aspect Learning},
  author={Cheng, Hao and Wang, Shuo and Lu, Wensheng and Zhang, Wei and Zhou, Mingyang and Lu, Kezhong and Liao, Hao},
  booktitle={Proceedings of the 61st Annual Meeting of the Association for Computational Linguistics (Volume 1: Long Papers)},
  pages={51--64},
  year={2023}
}

@inproceedings{maple,
  title={Maple: Enhancing review generation with multi-aspect prompt learning in explainable recommendation},
  author={Yang, Ching-Wen and Feng, Zhi-Quan and Lin, Ying-Jia and Chen, Che Wei and Wu, Kun-da and Xu, Hao and Jui-Feng, Yao and Kao, Hung-Yu},
  booktitle={Proceedings of the 63rd Annual Meeting of the Association for Computational Linguistics (Volume 1: Long Papers)},
  pages={31803--31821},
  year={2025}
}

@article{shap,
  title={A unified approach to interpreting model predictions},
  author={Lundberg, Scott M and Lee, Su-In},
  journal={Advances in neural information processing systems},
  volume={30},
  year={2017}
}

@inproceedings{manyshap,
  title={The many Shapley values for model explanation},
  author={Sundararajan, Mukund and Najmi, Amir},
  booktitle={International conference on machine learning},
  pages={9269--9278},
  year={2020},
  organization={PMLR}
}

@article{conceptshap,
  title={On completeness-aware concept-based explanations in deep neural networks},
  author={Yeh, Chih-Kuan and Kim, Been and Arik, Sercan and Li, Chun-Liang and Pfister, Tomas and Ravikumar, Pradeep},
  journal={Advances in neural information processing systems},
  volume={33},
  pages={20554--20565},
  year={2020}
}

@inproceedings{hedge,
  title={Generating hierarchical explanations on text classification via feature interaction detection},
  author={Chen, Hanjie and Zheng, Guangtao and Ji, Yangfeng},
  booktitle={Proceedings of the 58th Annual Meeting of the Association for Computational Linguistics},
  pages={5578--5593},
  year={2020}
}

@article{prefshap,
  title={Explaining preferences with shapley values},
  author={Hu, Robert and Chau, Siu Lun and Ferrando Huertas, Jaime and Sejdinovic, Dino},
  journal={Advances in Neural Information Processing Systems},
  volume={35},
  pages={27664--27677},
  year={2022}
}

@inproceedings{amazon,
  title={Justifying recommendations using distantly-labeled reviews and fine-grained aspects},
  author={Ni, Jianmo and Li, Jiacheng and McAuley, Julian},
  booktitle={Proceedings of the 2019 conference on empirical methods in natural language processing and the 9th international joint conference on natural language processing (EMNLP-IJCNLP)},
  pages={188--197},
  year={2019}
}

@article{face,
  title={Face: A general framework for mapping collaborative filtering embeddings into llm tokens},
  author={Wang, Chao and Song, Yixin and Ye, Jinhui and Qin, Chuan and Shen, Dazhong and Liu, Lingfeng and Wang, Xiang and Zhang, Yanyong},
  journal={Advances in Neural Information Processing Systems},
  volume={38},
  pages={146012--146039},
  year={2026}
}

@inproceedings{cedar,
  title={CEDAR: Controlled and Event-Driven Demand Forecasting via Residual Decomposition},
  author={Meng, Junjie and Zhang, Ranxu and Zhang, Zi-an and Liu, Shujun and Qi, Xiaoning and Xu, Xiaozhou and Zhang, Yanyong and Xiong, Hui and Wang, Chao},
  booktitle={Proceedings of the 32nd ACM SIGKDD Conference on Knowledge Discovery and Data Mining V. 2},
  pages={7797--7808},
  year={2026}
}

@article{personalized,
  title={Personalized and explainable employee training course recommendations: A bayesian variational approach},
  author={Wang, Chao and Zhu, Hengshu and Wang, Peng and Zhu, Chen and Zhang, Xi and Chen, Enhong and Xiong, Hui},
  journal={ACM Transactions on Information Systems (TOIS)},
  volume={40},
  number={4},
  pages={1--32},
  year={2021},
  publisher={ACM New York, NY}
}

@article{setrank,
  title={Setrank: A setwise bayesian approach for collaborative ranking in recommender system},
  author={Wang, Chao and Zhu, Hengshu and Zhu, Chen and Qin, Chuan and Chen, Enhong and Xiong, Hui},
  journal={ACM Transactions on Information Systems},
  volume={42},
  number={2},
  pages={1--32},
  year={2023},
  publisher={ACM New York, NY, USA}
}

@inproceedings{hierarchical,
  title={Hierarchical time-aware mixture of experts for multi-modal sequential recommendation},
  author={Zhang, Shengzhe and Chen, Liyi and Shen, Dazhong and Wang, Chao and Xiong, Hui},
  booktitle={Proceedings of the ACM on Web Conference 2025},
  pages={3672--3682},
  year={2025}
}

@inproceedings{rethinking,
  title={Rethinking Popularity Bias in Collaborative Filtering via Analytical Vector Decomposition},
  author={Liu, Lingfeng and Song, Yixin and Shen, Dazhong and Yin, Bing and Li, Hao and Zhang, Yanyong and Wang, Chao},
  booktitle={Proceedings of the 32nd ACM SIGKDD Conference on Knowledge Discovery and Data Mining V. 1},
  pages={879--890},
  year={2026}
}

@misc{revisiting,
      title={Revisiting Graph Collaborative Filtering: A Propagator-Conditioned Optimization Perspective}, 
      author={Lingfeng Liu and Hongyu Gu and Ying Sun and Shijin Wang and Chao Wang},
      year={2026},
      eprint={2612.09108},
      archivePrefix={arXiv},
      primaryClass={cs.IR},
      url={https://arxiv.org/abs/2612.09108}, 
}


\end{document}